\documentclass[a4paper,11pt]{article}
\let\latexoriginalcedilla\c

\usepackage{amsmath,amssymb,mathtools}
\allowdisplaybreaks[1]
\usepackage{color}
\usepackage{graphicx}
\usepackage{subfigure}
\usepackage{cite}
\usepackage[colorlinks=true,linkcolor=red,citecolor=blue,urlcolor=blue,bookmarks]{hyperref}
\usepackage{multirow,makecell}
\usepackage{textcomp}
\usepackage{wasysym}
\usepackage{ulem}

\usepackage{verbatim}

\usepackage[utf8]{inputenc}
\usepackage[T1]{fontenc}

\usepackage{array}

\usepackage{diagbox}  

\usepackage[text={17.1cm,24.6cm},centering]{geometry} 

\numberwithin{equation}{section}

\def \be {\begin{equation}}
\def \ee {\end{equation}}
\def \ba {\begin{array}}
\def \ea {\end{array}}
\def \bea {\begin{eqnarray}}
\def \eea {\end{eqnarray}}

\def \c {\gamma}

\def \f {\frac}

\def \arcsinh {\mathop{\rm arcsinh}}

\def \tr {\textrm{tr}}

\def \and {{~\textrm{and}~}}

\def \CFT {{\textrm{CFT}}}

\def \cl {{\textrm{cl}}}

\def \AdS {{\textrm{AdS}}}
\def \CFT {{\textrm{CFT}}}

\usepackage{tikz}
\usetikzlibrary{arrows}

\DeclareRobustCommand{\Sch}[2]{\{#1,#2\}}
\DeclareMathOperator{\Res}{Res}
\DeclareMathOperator{\csch}{csch}

\hypersetup{pdftitle={Holographic Renyi fidelity between thermal states on an interval},pdfauthor={Xiaohan Zhang and Jiaju Zhang}}

\let\c\latexoriginalcedilla

\begin{document}

\title{
\textbf{Holographic R\'enyi fidelity \\ between thermal states on an interval}
}

\author{
Xiaohan Zhang
and
Jiaju Zhang\footnote{Corresponding author: jiajuzhang@tju.edu.cn}
}
\date{}
\maketitle
\vspace{-10mm}
\begin{center}
{\it
Center for Joint Quantum Studies and Department of Physics, School of Science, Tianjin University, 135 Yaguan Road, Tianjin 300350, China
}
\vspace{10mm}
\end{center}

\begin{abstract}
We study the normalized R\'enyi fidelity between the reduced density matrices of a single interval in two thermal states of a two-dimensional conformal field theory (CFT), and its negative logarithm, the R\'enyi--Bhattacharyya distance. We evaluate the classical Einstein action on the connected alternating-temperature replica branch in three-dimensional anti-de Sitter gravity. The conformal map of the two-cylinder quotient reduces the problem to a single real modulus and yields a cutoff-independent expression for arbitrary temperatures and interval lengths. A direct CFT derivation based on the stress-tensor Ward identity on the genus-zero replica surface yields the same formula. The integer-index formula therefore applies to general unitary nonchiral two-dimensional CFTs with a unique normalizable vacuum separated by a gap from the rest of the discrete spectrum on the circle, not only to holographic CFTs. The universal integer-index result is exact at arbitrary central charge in the infinite-line single-interval setting. Its dependence on the continued replica index is encoded in two geometric functions. We obtain explicit short-interval, long-interval, small-temperature-contrast, and vacuum limits. The continued expression is strictly positive and strictly increasing with interval length for every positive index when the temperatures are unequal. The continued result agrees with the twist-operator expansion through order $\ell^8$ and with the extensive global Gibbs limit.

\end{abstract}

\baselineskip 18pt
\thispagestyle{empty}
\newpage

\tableofcontents

\section{Introduction} \label{sec:intro}

Distinguishing two states when only part of a system is accessible is a recurring problem in quantum physics and information theory. Overlap measures quantify this distinguishability. Uhlmann's fidelity \cite{Uhlmann:1976def} is a standard choice, tied to the Bures metric \cite{Bures:1969rqp} and studied in several variants \cite{Uhlmann:2011rcv,Liang:2018yey,Wang:2008gcy}. A classical analogue is the Bhattacharyya overlap \cite{Bhattacharyya:1943qzv}. For the reduced density matrices $\rho_{A,\beta_1}$ and $\rho_{A,\beta_2}$ of a subsystem $A$ in two thermal states, we study the normalized R\'enyi fidelity $F_p$ and the R\'enyi-Bhattacharyya distance $B_p=-\log F_p$ defined in \eqref{RenyiF} \cite{Parez:2022sgc,Wang:2026sad}. The index $p=\frac12$ corresponds to the Uhlmann root fidelity, and $F_p=1$ when the two reduced states coincide.

Fidelity and related overlap measures diagnose quantum phase transitions and criticality \cite{Zanardi:2006mgo,Gu:2008dyh,Paunkovic:2007ywz}, thermal transitions \cite{Quan:2008hmz}, non-equilibrium dynamics \cite{Parez:2025wtd,Parez:2025psa}, and conformal interfaces or thermalization \cite{Zhou:2017qfh,Cardy:2014rqa}. In quantum field theory, relative entropy and suitable R\'enyi extensions quantify distinguishability of subregion states, while modular Hamiltonians provide a complementary description \cite{Casini:2004bw,Lashkari:2014yva,Lashkari:2015dia,Kudler-Flam:2022zgm}. Trace and Schatten distances have also been used to probe eigenstate thermalization in CFTs \cite{Zhang:2019wqo,Zhang:2019itb,Zhang:2019kwu,Fagotti:2013srf,Basu:2017kzo,Zhang:2020ouz,Zhang:2020txb,Brehm:2020zri,He:2017txy,He:2017vyf,Lin:2016dxa}. In holography, fidelity susceptibility, the reduced-state Bures metric, and Uhlmann transport have geometric dual descriptions \cite{Miyaji:2015woj,Alishahiha:2017cuk,Mazhari:2016yng,Gan:2017qkz,Suzuki:2019xdq,Kusuki:2019hcg,Kirklin:2019ror,Yang:2021enf,Gerbershagen:2024qlz}, and exact global thermal overlaps have been computed \cite{Xiao:2023hnh}. For subregions in two-dimensional CFTs, twist-operator methods have been applied to single intervals \cite{Calabrese:2004eu,Calabrese:2009qy,Headrick:2010zt,Chen:2013kpa} and to two disjoint intervals \cite{Headrick:2010zt,Calabrese:2010he,Rajabpour:2011pt,Chen:2013kpa}, yielding short-distance expansions of the fidelity \cite{Sui:2025qve,Wang:2026sad}, but a result valid at arbitrary interval length and temperature contrast is still missing.

Here we compute the classical contribution to $B_p$ on a specified connected locally hyperbolic branch in three-dimensional Einstein gravity. For integer $p$, we evaluate the classical gravitational action on a Euclidean filling whose boundary is built from $2p$ thermal cylinders individually dual to the planar BTZ geometry \cite{Banados:1992wn} at alternating temperatures, glued cyclically along the interval. After including the standard counterterms, the normalized overlap is independent of the cutoff \cite{Gibbons:1976ue,Brown:1992br,Henningson:1998gx,deHaro:2000vlm,Skenderis:2002wp}. The same formula also applies to general two-dimensional CFTs under the conditions specified below, not just to theories with Einstein gravity duals. For a single interval on the infinite line, the stress-tensor Ward identity on the vacuum-capped genus-zero replica surface gives the universal integer-index result at arbitrary central charge. The field-theory argument uses a common local endpoint normalization, a unique normalizable vacuum with a discrete circle spectrum and a nonzero gap in a unitary nonchiral CFT, and the replica geometry. We use the natural continuation of the resulting expression to positive real $p$, without assuming a separate bulk geometry at $p=\frac12$.

The resulting $B_{p,\cl}$ vanishes at equal temperatures and is invariant under overall rescalings and under exchanging the two states. Its dependence on the R\'enyi index involves only two functions of the temperatures and the interval length, which implies exact linear relations among distances at different indices. For unequal temperatures, $B_{p,\cl}$ is strictly positive and strictly increasing with interval length for all real $p>0$, with a unique minimum as a function of $p$. At $p=\frac12$ the result reduces to a single geometric function. We also obtain explicit limits. At short intervals the leading term is of order $\ell^4$ and quadratic in $\beta_1^{-2}-\beta_2^{-2}$. At large intervals the growth rate agrees with that of the global thermal states. We further analyze nearly equal temperatures and the limit with one zero temperature.

The paper is organized as follows. Section~\ref{sec:setup} sets up the thermal interval states and the endpoint variation of the action. Section~\ref{sec:single} computes the single-cylinder moments. Section~\ref{sec:two} derives the mixed moments: Section~\ref{sec:quotient} constructs the quotient geometry, and Section~\ref{sec:mixaction} evaluates the classical action. Section~\ref{sec:fid} presents the main result, the root fidelity, several limiting regimes, and the scope of the saddle. Section~\ref{sec:annulus} independently derives the result within general two-dimensional CFTs and briefly discusses the continuation to real indices. Section~\ref{sec:concl} summarizes our findings.

\section{Holographic setup and endpoint variation of the gravitational action} \label{sec:setup}

Consider two thermal states of a two-dimensional \CFT{} on the infinite line with inverse temperatures $\beta_i>0$ ($i=1,2$). We regulate density matrices and traces using a common UV regulator and an implicit infrared regulator. The infinite-line limit is taken before the UV regulator is removed. Let $H$ be the CFT Hamiltonian, $Z_\beta = \tr \mathrm{e}^{-\beta H}$ the thermal partition function, and $\rho_\beta = \mathrm{e}^{-\beta H}/Z_\beta$ the normalized thermal state. We reduce $\rho_\beta$ to the interval $A=[-\ell/2,\ell/2]$ of length $\ell>0$ on the $\tau=0$ slice of Euclidean time $\tau$, writing $\rho_{A,\beta_i}=\tr_{\bar A}\rho_{\beta_i}$ for the reduced density matrix (RDM), where $\bar A$ is the complement of $A$; each RDM satisfies $\tr_A\rho_{A,\beta_i}=1$. The normalized R\'enyi fidelity $F_p$ and its negative logarithm, the R\'enyi-Bhattacharyya distance $B_p=-\log F_p$, are defined for $p>0$ by \cite{Uhlmann:1976def,Bures:1969rqp,Parez:2022sgc,Wang:2026sad}
\be \label{RenyiF}
F_p = \frac{\tr_A[(\rho_{A,\beta_1}\rho_{A,\beta_2})^p]}{\sqrt{\tr_A(\rho_{A,\beta_1}^{2p})\,\tr_A(\rho_{A,\beta_2}^{2p})}}.
\ee
More generally, the numerator is understood as the positive-operator trace $\tr_A[(\sqrt{\rho_{A,\beta_1}}\rho_{A,\beta_2}\sqrt{\rho_{A,\beta_1}})^p]$. At integer $p$, cyclicity of the trace makes this agree with the form written explicitly in \eqref{RenyiF}, whereas for non-integer $p$ this positive trace is the spectral definition of the real-index quantity, following standard replica computations of fidelity in 2D CFTs \cite{Parez:2022sgc,Sui:2025qve} and holography \cite{Xiao:2023hnh}. Since $\sqrt{\rho_{A,\beta_1}}\rho_{A,\beta_2}\sqrt{\rho_{A,\beta_1}}$ and $\sqrt{\rho_{A,\beta_2}}\rho_{A,\beta_1}\sqrt{\rho_{A,\beta_2}}$ share the same nonzero spectrum, this trace is symmetric under $\beta_1\leftrightarrow\beta_2$ at all $p>0$. At $p=\f12$ the denominator equals unity by RDM normalization and $F_{1/2}$ is the root Uhlmann fidelity; at $p=1$ the numerator is the Hilbert--Schmidt overlap. When the RDMs commute, the numerator reduces to $\tr_A(\rho_{A,\beta_1}^p\rho_{A,\beta_2}^p)$; when they do not, the positive-operator trace above is essential. The ratio is positive and normalized so that $F_p=1$ when the two RDMs coincide, while the single-state moments in the denominator cancel its UV factors (Section~\ref{sec:fid}). Moreover, the Schatten H\"older inequality $\|\rho_{A,\beta_1}^{1/2}\rho_{A,\beta_2}^{1/2}\|_{2p}\le\|\rho_{A,\beta_1}^{1/2}\|_{4p}\|\rho_{A,\beta_2}^{1/2}\|_{4p}$ implies $F_p\le1$, and hence $B_p\ge0$, for every $p>0$ for which the regulated traces exist. Even when the Schatten expressions are quasi-norms, weak log-majorization of the singular values of a product, followed by ordinary Cauchy--Schwarz on the positive powers of the singular values, gives the stated bound. Here, the term distance denotes the conventional logarithmic overlap and does not imply that $B_p$ satisfies a triangle inequality. When $\beta_1\neq\beta_2$ and $\ell>0$, the two RDMs in general do not commute, so $F_p$ is computed by the replica trick on multi-cylinder geometries \cite{Kirklin:2019ror,Parez:2022sgc,Wang:2026sad}.

We compute $F_p$ holographically via the AdS/CFT correspondence \cite{Maldacena:1997re} in three-dimensional Einstein gravity with \AdS{} radius $L$ and Newton constant $G$. The Brown--Henneaux central charge is \cite{Brown:1986nw}
\be \label{central}
c = c_L = c_R = \frac{3L}{2G}.
\ee
Throughout, formulas include both chiral sectors; restricting to one chirality alone would divide the result by two. At leading order in the semiclassical large-$c$ expansion, we evaluate the on-shell action on a selected classical saddle and denote the corresponding branch quantities by $F_{p,\cl}$ and $B_{p,\cl}=-\log F_{p,\cl}$. Identifying them with the leading physical result requires control over both the analytic continuation and the saddle selection.

The Euclidean gravitational action with renormalization counterterms is \cite{Gibbons:1976ue,Brown:1992br,Henningson:1998gx,deHaro:2000vlm,Skenderis:2002wp}
\be \label{Iren}
I = -\frac{1}{16\pi G}\int_M \sqrt{g}\left(\mathcal R+\frac{2}{L^2}\right)\mathrm{d}^3x
-\frac{1}{8\pi G}\int_{\partial M}\sqrt{h}\,K\,\mathrm{d}^2x
+\frac{1}{8\pi G L}\int_{\partial M}\sqrt{h}\,\mathrm{d}^2x,
\ee
where $\mathcal R$ is the bulk Ricci scalar and $h_{ij}$ and $K$ are the induced metric and trace of extrinsic curvature at the radial cutoff. Equation \eqref{Iren} displays the terms relevant on the flat cutoff patches. On curved or regulated endpoint patches the appropriate anomaly, boundary and corner terms are understood. On replica saddles with conical points at the interval endpoints, we excise small disks of cutoff scale $\epsilon$ around the endpoints and include the corresponding boundary terms in $I$. A cosmic-brane formulation further requires an appropriate replica quotient and deficit angle \cite{Lewkowycz:2013nqa,Dong:2016fnf}. Cutoffs at spatial infinity are chosen compatibly across all replica geometries. Partition functions are obtained as $Z=\mathrm{e}^{-I}$ on the corresponding Euclidean saddle, so the action on a single thermal cylinder of period $\beta$ is $I_\beta=-\log Z_\beta$.

We will use the classical planar BTZ action \cite{Banados:1992wn,Cardy:1986ie}. With spatial coordinate $x$ of regulated length $V_x$, the Euclidean planar BTZ metric is $\frac{\mathrm{d}s^2}{L^2}=(R^2-R_{\rm h}^2)\,\mathrm{d}\tau^2+\frac{\mathrm{d}R^2}{R^2-R_{\rm h}^2}+R^2\,\mathrm{d}x^2$ with $\tau\sim\tau+\beta$, and regularity at the horizon fixes $\beta R_{\rm h}=2\pi$. Evaluating the bulk, Gibbons--Hawking and linear counterterm contributions of \eqref{Iren} at radial cutoff $R=R_c$, all $R_c$-dependent pieces cancel as $R_c\to\infty$, giving
\be \label{IBT}
I_\beta = -\frac{L\beta V_x R_{\rm h}^2}{16\pi G} = -\frac{\pi c V_x}{6\beta},
\ee
where we used $\beta R_{\rm h}=2\pi$ and \eqref{central}. Since $I_\beta$ depends only on $\beta$ and $V_x$, we have $\partial_\ell I_\beta=0$.

Write the boundary coordinate as $w=x+\mathrm{i}\tau$, with $\mathrm{i}^2=-1$, and let $\bar w=x-\mathrm{i}\tau$. For a locally hyperbolic filling, uniformization to the flat plane is achieved by a developing map $w\mapsto f(w)$. The bulk metric takes the Fefferman--Graham form \cite{deHaro:2000vlm,Skenderis:2002wp}
\be \label{FG}
\begin{aligned}
\frac{\mathrm{d}s^2}{L^2} &= \frac{\mathrm{d}\eta^2 + g_{ij}(\eta,x)\,\mathrm{d}x^i\mathrm{d}x^j}{\eta^2},\\
g_{(0)} &= \mathrm{d}w\,\mathrm{d}\bar w,\\
g_{(2)} &= -\frac12\left(\Sch{f}{w}\,\mathrm{d}w^2 + \{\bar f,\bar w\}\,\mathrm{d}\bar w^2\right),
\end{aligned}
\ee
where the conformal boundary is approached as $\eta\to0$, $g_{(0)}$ and $g_{(2)}$ are the coefficients in $g_{ij}=g_{(0)ij}+\eta^2 g_{(2)ij}+O(\eta^4)$, and odd powers of $\eta$ are absent in three-dimensional Einstein gravity with locally conformally flat boundary metric \cite{deHaro:2000vlm,Skenderis:2002wp}. Here $\Sch{f}{w}=\frac{f'''}{f'}-\frac32\big(\frac{f''}{f'}\big)^2$ is the Schwarzian derivative, and similarly for $\bar f$. The holographic stress tensor $T_{ij}$ extracted from \eqref{FG} has component $T_{ww}=\frac{L}{8\pi G}g_{(2)ww}=-\frac{L}{16\pi G}\Sch{f}{w}$, where the trace term drops out for $g_{(0)}=\mathrm{d}w\,\mathrm{d}\bar w$. Defining $T(w)\equiv-2\pi T_{ww}$ and $\bar T(\bar w)\equiv-2\pi T_{\bar w\bar w}$, and using \eqref{central}, we obtain
\be \label{stress}
T(w) = \frac{c}{12}\Sch{f}{w},
\ee
with $\bar T(\bar w)$ given by the antiholomorphic analogue. In the uniformizing coordinate $f$ the holomorphic stress form vanishes, and changing variables back to $w$ by the Schwarzian chain rule yields $T(w)=\frac{c}{12}\Sch{f}{w}$, reproducing the CFT stress obtained by uniformization. At a thermal end of period $\beta_i$ a uniformizing map is a M\"obius function of $\mathrm{e}^{2\pi w/\beta_i}$, giving $\Sch{f}{w}\to-2\pi^2/\beta_i^2$ and $T(w)\to-\pi^2 c/(6\beta_i^2)$, the standard thermal stress tensor.

To compute the variation of the on-shell action under a change in interval length, choose a boundary vector field $\xi^i$ that vanishes at the thermal ends and has constant components $\xi^w=\delta w_\star$ and $\xi^{\bar w}=\delta\bar w_\star$ near each endpoint. Inserting $\delta g_{(0)ij}=\nabla_i\xi_j+\nabla_j\xi_i$ into $\delta I=-\frac12\int\sqrt{g_{(0)}}T^{ij}\delta g_{(0)ij}\,\mathrm{d}^2x$ and using stress-tensor conservation reduces the variation to complete endpoint contours \cite{Faulkner:2013yia}. A meromorphic stress one-form can have higher-order poles; the contour selects the residue regardless of the leading pole order. Let $R_\star$ be the residue of $T(w)\,\mathrm dw$ in a local uniformizer of the full replica surface, with $\bar R_\star$ the antiholomorphic counterpart. With the orientation around an excised disk,
\be\label{dInvar}
\delta I_n=-\sum_\star\left(R_\star\,\delta w_\star+\bar R_\star\,\delta\bar w_\star\right).
\ee
For a time-reflection-symmetric filling, $\bar R_\pm=R_\pm$. Spatial reflection about $w=0$, which exchanges the endpoints $w_\pm=\pm\ell/2$, gives $R_-=-R_+$; hence $\partial_\ell I_n=-2R_+$. Here $R_+$ always denotes the residue on the full replica surface.
\be\label{dIdell}
\frac{\partial I_n}{\partial\ell}=-2R_+.
\ee
For the mixed cover we instead use the actual shift-by-two symmetry and complete contour in Section~\ref{sec:mixaction}; a single turn in $w$ need not preserve the sheet temperature. On the unreplicated cylinder there is no endpoint pole.

To evaluate endpoint residues in practice we pull back $T(w)\,\mathrm{d}w$ to the intermediate complex-plane coordinate $z$ used in sections~\ref{sec:single} and \ref{sec:two}, writing $w=w(z)$ and $w'(z)=\mathrm{d}w/\mathrm{d}z$. Using \eqref{stress} and the chain rule for the Schwarzian derivative gives
\be \label{pullback}
T(w)\,\mathrm{d}w = \frac{c}{12}\,\frac{\Sch{f}{z}-\Sch{w}{z}}{w'(z)}\,\mathrm{d}z.
\ee
We choose the locally hyperbolic filling described by the genus-zero developing maps below, with vacuum thermal-end conditions in the compactified coordinates. For integer replica indices the endpoint variation fixes the regulated action on this branch. We continue the resulting expression to positive real $p$; at $p=\frac12$ no separate one-sheet alternating-temperature bulk geometry is constructed. Section~\ref{sec:annulus} gives a direct CFT derivation and discusses the real-index continuation.

\section{R\'enyi moments from a single thermal cylinder} \label{sec:single}

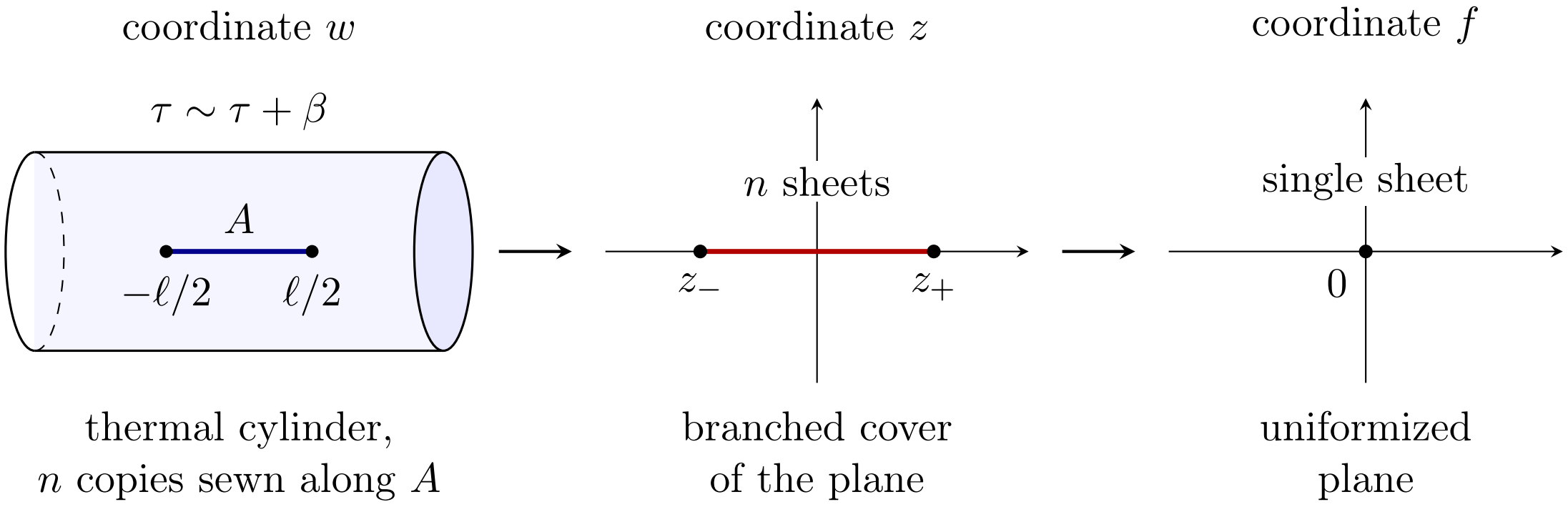
\begin{figure}[!htb]
\centering
\begin{tikzpicture}[font=\normalsize,x=1.35cm,y=1.35cm,>=stealth]
 \fill[blue!4] (0.1,-0.68) rectangle (2.9,0.68);
 \draw[semithick] (0.1,0.68) arc[start angle=90,end angle=270,x radius=0.2,y radius=0.68];
 \draw[dashed,thin] (0.1,-0.68) arc[start angle=-90,end angle=90,x radius=0.2,y radius=0.68];
 \draw[semithick] (0.1,0.68)--(2.9,0.68);
 \draw[semithick] (0.1,-0.68)--(2.9,-0.68);
 \fill[blue!9] (2.9,0) ellipse [x radius=0.2,y radius=0.68];
 \draw[semithick] (2.9,0) ellipse [x radius=0.2,y radius=0.68];
 \draw[line width=1.3pt,blue!55!black] (1.0,0)--(2.0,0);
 \fill (1.0,0) circle (1.7pt); \fill (2.0,0) circle (1.7pt);
 \node[above=1pt] at (1.5,0) {$A$};
 \node[below=1pt] at (1.0,-0.03) {$-\ell/2$};
 \node[below=1pt] at (2.0,-0.03) {$\ell/2$};
 \node[above=2pt] at (1.5,0.68) {$\tau\sim\tau+\beta$};
 \node at (1.5,1.55) {coordinate $w$};
 \node[align=center] at (1.5,-1.40) {thermal cylinder,\\ $n$ copies sewn along $A$};
 \draw[->,thick] (3.28,0) -- (3.78,0);
 \draw[->] (4.01,0) -- (6.91,0);
 \draw[->] (5.46,-0.9) -- (5.46,1.05);
 \draw[line width=1.3pt,red!70!black] (4.66,0) -- (6.26,0);
 \fill (4.66,0) circle (1.8pt); \fill (6.26,0) circle (1.8pt);
 \node[below=2pt] at (4.66,0) {$z_-$};
 \node[below=2pt] at (6.26,0) {$z_+$};
 \node[fill=white,inner sep=1.5pt] at (5.46,0.48) {$n$ sheets};
 \node at (5.46,1.55) {coordinate $z$};
 \node[align=center] at (5.46,-1.40) {branched cover\\ of the plane};
 \draw[->,thick] (7.14,0) -- (7.64,0);
 \draw[->] (7.87,0) -- (10.57,0);
 \draw[->] (9.22,-0.9) -- (9.22,1.05);
 \fill (9.22,0) circle (1.8pt);
 \node[below left=1pt] at (9.22,0) {$0$};
 \node[fill=white,inner sep=1.5pt] at (9.22,0.48) {single sheet};
 \node at (9.22,1.55) {coordinate $f$};
 \node[align=center] at (9.22,-1.40) {uniformized\\ plane};
\end{tikzpicture}
\caption{Uniformization of the single-temperature replica geometry along $w\to z\to f$. Left: one of the $n$ thermal cylinders of period $\beta$ with coordinate $w$, interval $A=[-\ell/2,\ell/2]$. Middle: the $n$-sheeted branched cover of the complex plane with coordinate $z$, branched at $z_\pm=\mathrm{e}^{\pm\pi\ell/\beta}$. Right: the uniformized single-sheeted plane with coordinate $f$. The coordinate transformations $w\to z$ and $z\to f$ are given in \eqref{zmap} and \eqref{fone}.}
\label{fig:single}
\end{figure}

As a first application of \eqref{dIdell}, and to obtain the denominator of \eqref{RenyiF}, we compute $\tr_A\rho_{A,\beta}^n$ on a thermal cylinder of period $\beta$. The corresponding replica geometry is uniformized through the sequence $w\to z\to f$ shown in Figure~\ref{fig:single}. On the boundary cylinder $w=x+\mathrm{i}\tau$ with $\tau\sim\tau+\beta$ (left panel, coordinate $w$), the endpoints of $A$ lie at $w_\pm=\pm\ell/2$. The exponential map
\be \label{zmap}
z = \mathrm{e}^{2\pi w/\beta},
\ee
sends one thermal cylinder bijectively onto the punctured complex $z$ plane (middle-panel base coordinate $z$), mapping $w_\pm$ to $z_\pm=\mathrm{e}^{\pm\pi\ell/\beta}$. For integer $n\geq1$, the replica geometry computing $\tr_A\rho_{A,\beta}^n$ consists of $n$ copies of this cylinder cut along $A$ and glued cyclically along the two banks of the slit. It is the cyclic $n$-sheeted cover of the $z$ plane branched at $z_+$ and $z_-$ ($n$ sheets in the middle panel). A developing map from this cover to the uniformized single-sheeted $f$ plane (right panel) is \cite{Calabrese:2004eu,Lewkowycz:2013nqa,Headrick:2010zt}
\be \label{fone}
f(z) = \left(\frac{z-z_+}{z-z_-}\right)^{1/n}.
\ee
To verify that \eqref{fone} is indeed a uniformization of the cyclic $n$-cover, note its monodromies: a counterclockwise loop around $z_+$ multiplies $f$ by $\mathrm{e}^{2\pi\mathrm{i}/n}$ (a cyclic permutation of the $n$ sheets) and a loop around $z_-$ multiplies it by $\mathrm{e}^{-2\pi\mathrm{i}/n}$. Their product is unity, so a loop enclosing both $z_+$ and $z_-$ returns on the same sheet. Consequently the punctures $z=0,\infty$, around which such a closed loop can be taken, are unbranched on the cover and $f$ is regular and noncritical there. Moreover, near $z_+$ on one sheet $f$ is locally invertible and maps a full neighborhood on the cover bijectively to a neighborhood of $f=0$. Thus, choosing a continuous branch of \eqref{fone} on the cut $z$ plane defines a single-valued map from the entire cover onto the $f$ plane.

In the cylinder coordinate $w$, composing \eqref{fone} with \eqref{zmap} gives $f\propto(w-w_+)^{1/n}$ near $w_+$ and $f^{-1}\propto(w-w_-)^{1/n}$ near $w_-$. Hence one closed counterclockwise circuit around $f=0$ on the uniformized plane lifts to $n$ turns around $w_+$ in the base $w$ plane: the total conical opening angle on the cover is $2\pi n$, sweeping angle $2\pi$ per sheet in $w$ as expected for $n$ sewn cylinders.

To compute $R_+$ from \eqref{pullback} in terms of $z$, note that near $w_+$ the map \eqref{zmap} is locally invertible with $w'(z_+)=\frac{\beta}{2\pi z_+}\neq0$. The residue is invariant under this coordinate change on a single sheet, and the full endpoint contour projects to $n$ turns around $z_+$. Thus $R_+=n\,\Res_{z=z_+}\bigl(T(w)\,\mathrm{d}w\bigr)$. Since $(z-z_+)/(z-z_-)$ is a M\"obius function of $z$ its Schwarzian vanishes, and applying the chain rule to its $1/n$ power in \eqref{fone} gives
\be \label{schfz}
\Sch{f}{z} = \frac{1-n^{-2}}{2}\,\frac{(z_+-z_-)^2}{(z-z_+)^2(z-z_-)^2}.
\ee
Together with $\Sch{w}{z}=\frac{1}{2z^2}$ and $w'(z)=\frac{\beta}{2\pi z}$ from \eqref{zmap}, substitution into \eqref{pullback} and extraction of the simple pole at $z=z_+$ yield
\be \label{rplusone}
R_+ = n\,\Res_{z=z_+}\bigl(T(w)\,\mathrm{d}w\bigr)
= -\frac{\pi c}{12\beta}\left(n-\frac{1}{n}\right)\coth\frac{\pi\ell}{\beta}.
\ee
Using \eqref{dIdell} at replica index $n$ gives the length derivative of the replica action $I_n(\beta)$,
\be \label{dIn}
\frac{\partial I_n(\beta)}{\partial\ell}
= \frac{\pi c}{6\beta}\left(n-\frac{1}{n}\right)\coth\frac{\pi\ell}{\beta},
\ee
which vanishes at $n=1$, consistent with the absence of conical deficits on a single thermal cylinder. Analytically continuing \eqref{dIn} from integer $n\geq1$ gives $\partial_\ell I_n(\beta)$ at general replica index.

Let $Z_n(\beta)=\mathrm{e}^{-I_n(\beta)}$ be the partition function of the $n$-cylinder geometry. For integer $n\geq1$, sewing $n$ cylinders along $A$ cyclically computes the trace of the $n$-th power of the unnormalized reduced operator, and dividing by $Z_\beta^n$ enforces $\tr_A\rho_{A,\beta}=1$, giving \cite{Lewkowycz:2013nqa,Headrick:2010zt}
\be \label{trrhonratio}
\tr_A\rho_{A,\beta}^n = \frac{Z_n(\beta)}{Z_\beta^n} = \mathrm{e}^{-I_n(\beta)+nI_\beta}.
\ee
Since $I_\beta$ is independent of $\ell$ by \eqref{IBT}, \eqref{trrhonratio} implies $-\partial_\ell\log\tr_A\rho_{A,\beta}^n=\partial_\ell I_n(\beta)$ at integer $n$. Integrating \eqref{dIn} with respect to $\ell$ at fixed $\beta$ and cutoff $\epsilon$ (defined in Section~\ref{sec:setup}) leaves an $\ell$-independent integration constant. This constant is fixed by the CFT short-distance normalization: in the scaling regime $\epsilon\ll\ell\ll\beta$ the interval probes vacuum physics locally, so with unit-prefactor normalization of the twist two-point function the moment has asymptotics $(\ell/\epsilon)^{-\frac{c}{6}(n-1/n)}[1+o(1)]$ \cite{Calabrese:2004eu} (which also enforces unit normalization at $n=1$). Integrating \eqref{dIn} and fixing the additive constant by this asymptotics gives
\be \label{trrhon}
\tr_A\rho_{A,\beta}^n
= \left(\frac{\beta}{\pi\epsilon}\sinh\frac{\pi\ell}{\beta}\right)^{-\frac{c}{6}\left(n-\frac{1}{n}\right)}.
\ee
Equation \eqref{trrhon} denotes the universal branch expression with unit twist normalization; it is not an assertion of an exact finite-cutoff moment sequence. State-independent local twist factors cancel in the normalized overlap with the common endpoint prescription. The R\'enyi entropy $S_A^{(n)}=\frac{1}{1-n}\log\tr_A\rho_{A,\beta}^n$ and the entanglement entropy $S_A=\lim_{n\to1}S_A^{(n)}$ obtained from \eqref{trrhon} reproduce the standard single-interval thermal results \cite{Calabrese:2004eu,Calabrese:2009qy,Headrick:2010zt}. We use \eqref{trrhon} at index $2p$ for the denominator of \eqref{RenyiF}.

\section{The two-cylinder replica and mixed R\'enyi moments} \label{sec:two}

\subsection{Quotient geometry and the length modulus} \label{sec:quotient}

We compute the numerator $\tr_A[(\rho_{A,\beta_1}\rho_{A,\beta_2})^p]$ of \eqref{RenyiF} for integer $p\geq1$, with $n=2p$ thermal cylinders of alternating periods $\beta_1,\beta_2$. Cross-gluing consecutive cylinders along $A$ and sewing the complement $\bar A$ within each cylinder preserves the shift by two cylinders, so the geometric symmetry is $\mathbb Z_p$ rather than $\mathbb Z_{2p}$ \cite{Kirklin:2019ror,Parez:2022sgc,Wang:2026sad}. After quotienting, two cylinders of periods $\beta_1$ and $\beta_2$ remain, cross-glued along $A$. Compactification turns each cylinder into a sphere with two marked thermal ends, and sewing along one slit gives a sphere with four marked ends. The quotient has opening angle $4\pi$ at each endpoint. Thus $\mathrm{d}w$ is a meromorphic differential with four simple poles at the thermal ends and two simple zeros at the endpoints, consistent with divisor degree $-2$.

Using the spatial reflection symmetry, we place the branch points at $z=\pm1$ and the thermal punctures at $z=\pm P,\pm Q$, with
\[
-P<-1<-Q<0<Q<1<P.
\]
The residues of $\mathrm{d}w$ at the four punctures are fixed by the thermal periods. Single-valuedness at infinity then determines
\be \label{wpZ}
\frac{\mathrm{d}w}{\mathrm{d}z}
= -\frac{\beta_1 P}{\pi(z^2-P^2)} - \frac{\beta_2 Q}{\pi(z^2-Q^2)},
\ee
and hence
\be \label{wZ}
w(z) = \frac{\beta_1}{2\pi}\log\frac{z+P}{z-P}
+ \frac{\beta_2}{2\pi}\log\frac{z+Q}{z-Q} + \text{constant},
\ee
where logarithm branches are chosen to assign the appropriate imaginary thermal periods. On the quotient each endpoint has local degree two in $w$, independently of $p$, so $w-w_\pm\propto(z\mp1)^2$ and $w'(\pm1)=0$. The full cyclic $p$-cover then has degree $2p$ in $w$. Setting $w'(1)=0$ in \eqref{wpZ} gives
\be \label{wponezero}
\frac{\beta_1 P}{P^2-1} = \frac{\beta_2 Q}{1-Q^2}.
\ee

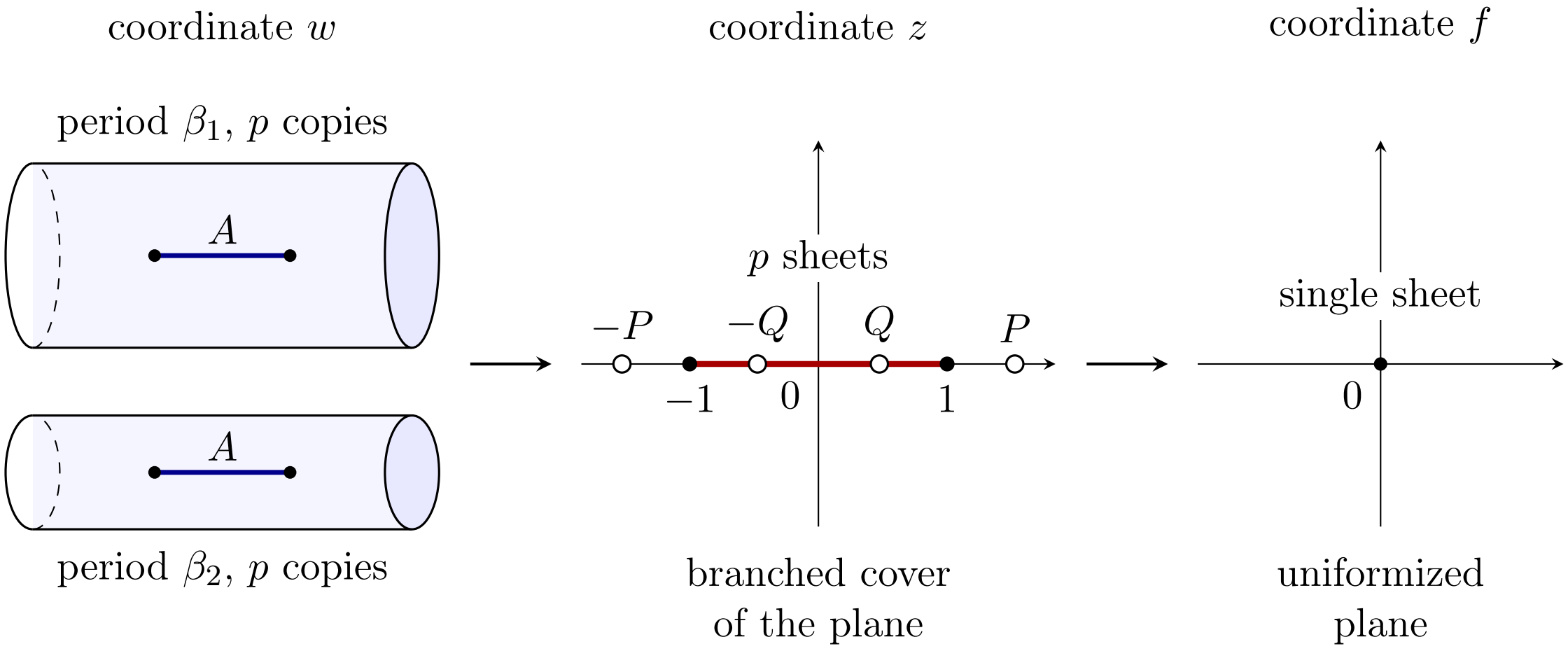
\begin{figure}[!htb]
\centering
\begin{tikzpicture}[font=\normalsize,x=1.28cm,y=1.28cm,>=stealth]
 \fill[blue!4] (0.1,0.12) rectangle (2.9,1.48);
 \draw[semithick] (0.1,1.48) arc[start angle=90,end angle=270,x radius=0.2,y radius=0.68];
 \draw[dashed,thin] (0.1,0.12) arc[start angle=-90,end angle=90,x radius=0.2,y radius=0.68];
 \draw[semithick] (0.1,1.48)--(2.9,1.48);
 \draw[semithick] (0.1,0.12)--(2.9,0.12);
 \fill[blue!9] (2.9,0.80) ellipse [x radius=0.2,y radius=0.68];
 \draw[semithick] (2.9,0.80) ellipse [x radius=0.2,y radius=0.68];
 \draw[line width=1.3pt,blue!55!black] (1.0,0.80)--(2.0,0.80);
 \fill (1.0,0.80) circle (1.7pt); \fill (2.0,0.80) circle (1.7pt);
 \node[above=2pt,inner sep=1pt] at (1.5,0.80) {$A$};
 \node[above=2pt] at (1.5,1.48) {period $\beta_1$, $p$ copies};

 \fill[blue!4] (0.1,-1.22) rectangle (2.9,-0.38);
 \draw[semithick] (0.1,-0.38) arc[start angle=90,end angle=270,x radius=0.2,y radius=0.42];
 \draw[dashed,thin] (0.1,-1.22) arc[start angle=-90,end angle=90,x radius=0.2,y radius=0.42];
 \draw[semithick] (0.1,-0.38)--(2.9,-0.38);
 \draw[semithick] (0.1,-1.22)--(2.9,-1.22);
 \fill[blue!9] (2.9,-0.80) ellipse [x radius=0.2,y radius=0.42];
 \draw[semithick] (2.9,-0.80) ellipse [x radius=0.2,y radius=0.42];
 \draw[line width=1.3pt,blue!55!black] (1.0,-0.80)--(2.0,-0.80);
 \fill (1.0,-0.80) circle (1.7pt); \fill (2.0,-0.80) circle (1.7pt);
 \node[above=2pt,inner sep=1pt] at (1.5,-0.80) {$A$};
 \node[below=2pt] at (1.5,-1.22) {period $\beta_2$, $p$ copies};

 \node at (1.5,2.50) {coordinate $w$};

 \draw[->,thick] (3.33,0) -- (3.93,0);

 \draw[->] (4.15,0) -- (7.65,0);
 \draw[->] (5.90,-1.20) -- (5.90,1.65);
 \draw[line width=1.6pt,red!65!black] (4.95,0) -- (6.85,0);
 \fill (4.95,0) circle (2pt);
 \fill (6.85,0) circle (2pt);
 \foreach \x in {4.45,5.45,6.35,7.35} {
   \fill[white] (\x,0) circle (2.3pt);
   \draw[semithick] (\x,0) circle (2.3pt);
 }
 \node[above=2pt] at (4.45,0) {$-P$};
 \node[above=2pt] at (5.45,0) {$-Q$};
 \node[above=2pt] at (6.35,0) {$Q$};
 \node[above=2pt] at (7.35,0) {$P$};
 \node[below=2pt] at (4.95,0) {$-1$};
 \node[below left=1pt] at (5.90,0) {$0$};
 \node[below=2pt] at (6.85,0) {$1$};
 \node[fill=white,inner sep=1.5pt] at (5.90,0.78) {$p$ sheets};
 \node at (5.90,2.50) {coordinate $z$};
 \node[align=center] at (5.90,-1.75) {branched cover\\ of the plane};

 \draw[->,thick] (7.88,0) -- (8.48,0);

 \draw[->] (8.70,0) -- (11.40,0);
 \draw[->] (10.05,-1.20) -- (10.05,1.65);
 \fill (10.05,0) circle (1.8pt);
 \node[below left=1pt] at (10.05,0) {$0$};
 \node[fill=white,inner sep=1.5pt] at (10.05,0.5) {single sheet};
 \node at (10.05,2.50) {coordinate $f$};
 \node[align=center] at (10.05,-1.75) {uniformized\\ plane};
\end{tikzpicture}
\caption{Uniformization of the two-temperature replica geometry along $w\to z\to f$, drawn for integer $p\geq1$. Left: $p$ copies of each of the two thermal cylinders of periods $\beta_1$ and $\beta_2$ ($2p$ cylinders in total, drawn with different thicknesses) with coordinate $w$, cut along $A$ and cross-glued cyclically. Middle: the $p$-sheeted cover of the complex plane with coordinate $z$, branched at $z=\pm1$ (filled dots, corresponding to $w_\pm=\pm\ell/2$), with thermal punctures at $z=\pm P,\pm Q$ (open circles); horizontal positions are schematic, ordered as $-P<-1<-Q<0<Q<1<P$. Right: the uniformized single-sheeted plane with coordinate $f$. Equation \eqref{wZ} relates $w$ and $z$, and \eqref{coverf} gives the map $z\to f$.}
\label{fig:quotient}
\end{figure}

Introduce $C_1=(P^2+1)/(P^2-1)>1$ and $C_2=(1+Q^2)/(1-Q^2)>1$. Then \eqref{wponezero} implies $\beta_1\sqrt{C_1^2-1}=\beta_2\sqrt{C_2^2-1}\equiv\kappa>0$, so $C_i$ take the form \eqref{kappadef} below, with $P=\beta_1(C_1+1)/\kappa>1$ and $Q=\kappa/[\beta_2(C_2+1)]\in(0,1)$. The branch-point positions $w(\pm1)=\pm\ell/2$ fix the additive constant in \eqref{wZ} and yield
\be \label{length}
\pi\ell = \beta_1\arcsinh\frac{\kappa}{\beta_1} + \beta_2\arcsinh\frac{\kappa}{\beta_2},
\ee
with
\be \label{kappadef}
C_1 = \sqrt{1+\frac{\kappa^2}{\beta_1^2}},\qquad C_2 = \sqrt{1+\frac{\kappa^2}{\beta_2^2}},
\ee
and
\be \label{dldk}
\pi\frac{\mathrm{d}\ell}{\mathrm{d}\kappa} = \frac{1}{C_1}+\frac{1}{C_2} > 0.
\ee
Thus \eqref{length} has a unique solution $\kappa>0$ for any $\ell,\beta_1,\beta_2>0$, and the reconstructed $P,Q$ satisfy the required ordering and \eqref{wponezero}. All relations up to this point are exact, without expansion in $\ell$ or $\beta_1-\beta_2$.

\subsection{Developing map, endpoint residue and integration} \label{sec:mixaction}

For integer $p$, the full alternating surface is the $p$-sheeted cyclic cover of the quotient $z$ plane branched at $z=\pm1$, and unbranched over the thermal punctures. Its compactification has genus zero by Riemann--Hurwitz, $2-2g=2p-2(p-1)=2$, and its full-cover developing coordinate is
\be \label{coverf}
f(z) = \left(\frac{z-1}{z+1}\right)^{1/p}.
\ee
Near $z=1$, \(w-w_+\propto(z-1)^2\) and \(f\propto(z-1)^{1/p}\), so \(f\propto(w-w_+)^{1/(2p)}\): the endpoint has the required \(2p\)-fold branching, and no conical singularity is introduced at the thermal ends. The developing coordinate describes a punctured sphere; each thermal end is unbranched. For noninteger $p>0$ the Schwarzian formula below defines an algebraic branch continuation rather than a constructed $p$-cover.

Since $f^p=(z-1)/(z+1)$ is M\"obius, its Schwarzian with respect to $z$ vanishes, and the chain rule gives \cite{Calabrese:2004eu,Lewkowycz:2013nqa}
\be \label{schfZ}
\Sch{f}{z} = \frac{2(1-p^{-2})}{(z^2-1)^2}.
\ee
Near $z=1$ the pulled-back stress one-form in \eqref{pullback} generically has a third-order pole at integer $p$, because the Schwarzian numerator has a double pole and $w'$ has a simple zero. The coefficient of its simple-pole term is the residue. With $z-1=\zeta^p$ in the local uniformizer of the full cover, the residue multiplies by the covering degree:
\be\label{rplusZ}
R_+=p\,\Res_{z=1}\bigl(T(w)\,\mathrm{d}w\bigr).
\ee
Using the complete-cover variation \eqref{dInvar} yields
\be\label{dI2pchain}
\frac{\partial I_{2p}^\times}{\partial\ell}
=-2R_+=-2p\,\Res_{z=1}\bigl(T(w)\,\mathrm{d}w\bigr).
\ee
For completeness, set $y=z-1$ and $U=(1-p^{-2})/2$. Expanding \eqref{wpZ} with \eqref{wponezero} gives $w'=a y(1+b y+d y^2+O(y^3))$, where $a=\kappa(C_1+C_2)/(2\pi)$, $b=C_1-C_2-\frac32$, and $d=(C_1-C_2-1)^2+C_1C_2$. Then $\Sch{w}{z}=-3/(2y^2)-b/y-b^2/2+O(y)$ and $\Sch{f}{z}=U(y^{-2}-y^{-1}+3/4+O(y))$. The residue in \eqref{pullback} is
\be\label{mixedresdetail}
\frac{c}{12a}\left[(U+\tfrac32)(b^2-d)-b(b-U)+\tfrac34U+\tfrac12b^2\right].
\ee

Evaluating the residue from \eqref{pullback}, \eqref{schfZ} and \eqref{wpZ}, and expressing $P,Q$ through $C_1,C_2,\kappa$, yields
\be \label{mixeddI}
\frac{\partial I_{2p}^\times}{\partial\ell}
= \frac{\pi c}{\kappa}\left[
\frac{2p\,(C_1-C_2)^2}{12(C_1+C_2)}
+ \frac{1}{6}\left(2p-\frac{1}{2p}\right)\frac{2C_1C_2-1}{C_1+C_2}
\right].
\ee

To integrate \eqref{mixeddI}, define two functions $\mathcal A(\ell)$ and $\mathcal B(\ell)$ by
\be \label{ABderiv}
\frac{\partial\mathcal A}{\partial\ell} = \frac{\pi}{\kappa}\frac{(C_1-C_2)^2}{2(C_1+C_2)},\qquad
\frac{\partial\mathcal B}{\partial\ell} = \frac{\pi}{\kappa}\frac{2C_1C_2-1}{C_1+C_2},
\ee
with $\kappa(\ell)$ from \eqref{length}. Using \eqref{dldk}, one checks directly that
\be \label{ABdef}
\begin{aligned}
\mathcal A &= \frac{\beta_1^2+\beta_2^2}{2\beta_1\beta_2}\log\frac{\beta_1 C_1+\beta_2 C_2}{\beta_1+\beta_2}
- \log\frac{C_1+C_2}{2},\\
\mathcal B &= \log\frac{\kappa(C_1+C_2)}{\pi\epsilon}.
\end{aligned}
\ee
The integration constants are fixed by $\mathcal A\to0$ and $\mathcal B-\log(\ell/\epsilon)\to0$ as $\ell\to0$. Integrating \eqref{mixeddI} in $\ell$ and using the short-distance twist normalization at $\ell\to0$ then gives
\be \label{mixedtrint}
-\log\tr_A[(\rho_{A,\beta_1}\rho_{A,\beta_2})^p]\big|_{\cl}
= \frac{c}{6}\left[2p\,\mathcal A + \left(2p-\frac{1}{2p}\right)\mathcal B\right].
\ee

As a check, at $\beta_1=\beta_2=\beta$ one has
\be \label{equalTparams}
\kappa = \beta\sinh\frac{\pi\ell}{2\beta},\qquad C_1 = C_2 = \cosh\frac{\pi\ell}{2\beta}.
\ee
Then $\mathcal A=0$ and $\kappa(C_1+C_2)=\beta\sinh(\pi\ell/\beta)$, so \eqref{mixedtrint} reduces exactly to $-\log\tr_A\rho_{A,\beta}^{2p}$ from \eqref{trrhon}, as required.

\section{Holographic R\'enyi fidelity and its limiting regimes} \label{sec:fid}

Combining \eqref{mixedtrint} with \eqref{trrhon} at index $2p$ in \eqref{RenyiF} gives the classical result $B_{p,\cl}=-\log F_{p,\cl}$ for integer $p$ on the selected branch. We use its displayed expression also for the continuation to real $p>0$. We will show in Section~\ref{sec:annulus} that the integer result can also be derived in general two-dimensional CFTs. The cutoff-dependent terms in $\mathcal B$ and the unreplicated thermal actions cancel, leaving the cutoff-independent main formula
\be \label{master}
\begin{split}
\frac{B_{p,\cl}}{c} ={}& \frac{2p}{6}\left[\frac{\beta_1^2+\beta_2^2}{2\beta_1\beta_2}\log\frac{\beta_1 C_1+\beta_2 C_2}{\beta_1+\beta_2}-\log\frac{C_1+C_2}{2}\right]\\
&+\frac{2p-(2p)^{-1}}{6}\log\frac{\kappa(C_1+C_2)}{\sqrt{\beta_1\beta_2\,\sinh\frac{\pi\ell}{\beta_1}\sinh\frac{\pi\ell}{\beta_2}}},
\end{split}
\ee
where $C_1,C_2$ and $\kappa$ are determined by \eqref{kappadef} and \eqref{length}. It is symmetric under $\beta_1\leftrightarrow\beta_2$, invariant under $(\ell,\beta_1,\beta_2)\mapsto(\lambda\ell,\lambda\beta_1,\lambda\beta_2)$, and vanishes at $\beta_1=\beta_2$ and in the limit $\ell\to0$.

Since $p$ appears only through $2p$ and $(2p)^{-1}$, the full index dependence is encoded in two functions of $(\ell,\beta_1,\beta_2)$:
\be \label{pstruct}
\frac{B_{p,\cl}}{c}=\frac{p}{3}\bigl(\mathcal A+\mathcal L\bigr)-\frac{\mathcal L}{12p},
\ee
where $\mathcal A$ is given by \eqref{ABdef} and the cutoff-independent function
\be\label{calLdef}
\mathcal L=\log\frac{\kappa(C_1+C_2)}{\sqrt{\beta_1\beta_2\sinh(\pi\ell/\beta_1)\sinh(\pi\ell/\beta_2)}}
\ee
is distinct from the cutoff-dependent $\mathcal B$ in \eqref{ABdef}. Hence any three indices are linearly related; in particular $B_{1/2,\cl}=\frac52B_{1,\cl}-B_{2,\cl}$. This linear relation follows from the two-function expression; departures from \eqref{pstruct} would signal contributions beyond it. The limits $p\to0$ and $p\to\infty$ are controlled by the two terms in \eqref{pstruct} and need not commute with the large-$c$ or cutoff limits.

\begin{figure}[!htb]
\centering
\includegraphics[width=0.90\textwidth]{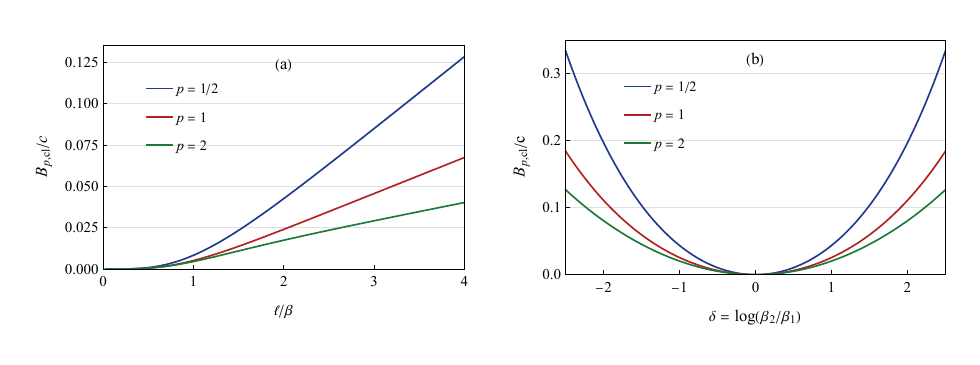}
\caption{Classical R\'enyi-Bhattacharyya distance $B_{p,\cl}/c$ from \eqref{master} for $p=\frac12,1,2$. (a) $\beta_1=\beta$, $\beta_2=2\beta$, plotted against $\ell/\beta$. (b) $\ell=\beta$ and $\beta_{1,2}=\beta\mathrm{e}^{\mp\delta/2}$ with $\beta=\sqrt{\beta_1\beta_2}$, plotted against $\delta=\log(\beta_2/\beta_1)$. In panel (a), $\beta=\beta_1$ and $B_{p,\cl}\to0$ as $\ell/\beta\to0$; in panel (b), the curves vanish at $\delta=0$ and are even in $\delta$.}
\label{fig:num}
\end{figure}

Denote $\mathcal D=\mathcal A+\mathcal L$. For unequal temperatures and $\ell>0$, the modulus relation \eqref{length} and elementary hyperbolic-function inequalities give $2(2C_1C_2-1)/S<\kappa\sum_{i=1}^2\beta_i^{-1}\coth(\pi\ell/\beta_i)<S-2/S$, where $S=C_1+C_2$. Consequently, differentiating \eqref{ABdef} and \eqref{calLdef} yields
\be\label{eq:DLsign}
\partial_\ell\mathcal D>0,\qquad \partial_\ell\mathcal L<0.
\ee
Both $\mathcal D$ and $\mathcal L$ vanish as $\ell\to0$. Hence $\mathcal D>0$, $\mathcal L<0$, and \eqref{pstruct} yields
\be\label{eq:allpmono}
B_{p,\cl}>0,\qquad \partial_\ell B_{p,\cl}>0\qquad(p>0).
\ee
Thus, at unequal temperatures, $F_{p,\cl}$ is strictly decreasing with interval length for every $p>0$. These are mathematical properties of the continued expression, not a proof of the analytic continuation or a general quantum data-processing theorem for normalized R\'enyi fidelities. At fixed unequal temperatures and length, $B_{p,\cl}/c$ is also strictly convex in $p$ and has a unique minimum at
\be\label{eq:pmin}
p_*=\frac12\sqrt{\frac{-\mathcal L}{\mathcal D}},
\qquad \partial_p^2(B_{p,\cl}/c)=-\frac{\mathcal L}{6p^3}>0.
\ee
In particular, for unequal temperatures and fixed nonzero interval length, the continued distance diverges at both ends of the positive index axis. This behavior should not be confused with the limit $p\to0^+$ of faithful finite-dimensional states at fixed regulator, for which $F_p\to1$. Figure~\ref{fig:num} illustrates the length and temperature-contrast dependence.

\subsection{Root fidelity and monotonicity} \label{sec:rootfid}

At $p=\frac12$ the coefficient $2p-(2p)^{-1}$ vanishes and \eqref{master} reduces to
\be \label{rootfid}
\frac{B_{1/2,\cl}}{c} = \frac{\mathcal A}{6}.
\ee
This is the root-index value of the continued classical saddle action, whose short-interval expansion has also been studied from twist-operator OPE \cite{Sui:2025qve,Wang:2026sad}. Because the alternating-temperature replica manifold exists only at integer $p$, \eqref{rootfid} is the analytic continuation of the classical saddle action, not an independent $n=1$ bulk filling.

From \eqref{rootfid} and \eqref{ABderiv}, for $\beta_1\neq\beta_2$,
\be \label{rootmonotone}
\frac{\partial}{\partial\ell}\left(\frac{B_{1/2,\cl}}{c}\right)
= \frac{\pi(C_1-C_2)^2}{12\kappa(C_1+C_2)} > 0.
\ee
With $B_{1/2,\cl}(0)=0$, it follows that $B_{1/2,\cl}$ increases strictly with $\ell$ and $F_{1/2,\cl}$ decreases, in agreement with monotonicity of Uhlmann fidelity under partial trace \cite{Uhlmann:1976def}.

\subsection{Nearly equal temperatures} \label{sec:nearby}

For $\beta_{1,2}=\beta\pm\delta\beta$ with $|\delta\beta|\ll\beta$, expanding \eqref{length} and \eqref{master} to second order in $\delta\beta$ gives
\be \label{nearbyB}
\begin{split}
\frac{B_{p,\cl}}{c} ={}& \frac{(\delta\beta)^2}{6\beta^2}\Biggl[2p\left(2\log\cosh\frac{\pi\ell}{2\beta}-\tanh^2\frac{\pi\ell}{2\beta}\right)\\
&+\left(2p-\frac{1}{2p}\right)\left(\frac12+2\tanh^2\frac{\pi\ell}{2\beta}-\frac{\pi\ell}{\beta}\coth\frac{\pi\ell}{\beta}+\frac{\pi^2\ell^2}{2\beta^2}\csch^2\frac{\pi\ell}{\beta}\right)\Biggr]+O\bigl((\delta\beta/\beta)^4\bigr).
\end{split}
\ee
Odd powers vanish by $\beta_1\leftrightarrow\beta_2$ symmetry. At $p=\frac12$,
\be \label{rootnear}
\frac{B_{1/2,\cl}}{c}
= \frac{(\delta\beta)^2}{6\beta^2}\left(2\log\cosh\frac{\pi\ell}{2\beta}-\tanh^2\frac{\pi\ell}{2\beta}\right)+O\bigl((\delta\beta/\beta)^4\bigr),
\ee
which gives the nearby-state limit relevant to linearized gravitational constructions of fidelity \cite{Kirklin:2019ror,Wang:2026sad}.

\subsection{Short intervals} \label{sec:short}

For $\ell\ll\min(\beta_1,\beta_2)$ and arbitrary temperature contrast, expanding \eqref{master} gives
\be \label{Bseries}
\begin{split}
\frac{B_{p,\cl}}{c} ={}& (q_1-q_2)^2\Bigg[\frac{p^2+2}{13824\,p}\ell^4
-\frac{(14p^2+19)(q_1+q_2)}{1658880\,p}\ell^6\\
&\quad+\frac{(3047p^2+3412)(q_1^2+q_2^2)+2(2017p^2+2252)q_1q_2}{3715891200\,p}\ell^8\Bigg]
+O(\ell^{10}),
\end{split}
\ee
with $q_i=\pi^2/\beta_i^2$. The leading term is $O(\ell^4)$ and quadratic in $q_1-q_2$, consistent with symmetry and with the short-interval twist-operator OPE \cite{Wang:2026sad,Chen:2013kpa}. At $p=\frac12$,
\be \label{Bhalfseries}
\frac{B_{1/2,\cl}}{c}
= (q_1-q_2)^2\left[\frac{\ell^4}{3072}-\frac{(q_1+q_2)\ell^6}{36864}
+\frac{53(q_1^2+q_2^2)+70q_1q_2}{23592960}\ell^8\right]+O(\ell^{10}).
\ee
These series agree term by term with the holomorphic-sector OPE results of \cite{Wang:2026sad} after including both chiral sectors\footnote{Equations (5.5) and (5.7) of \cite{Wang:2026sad} are holomorphic-sector results; in a nonchiral CFT the antiholomorphic sector contributes equally, already included in our \eqref{central}.}, and reproduce the subsystem-fidelity OPE framework of \cite{Sui:2025qve} at $p=\frac12$.

\subsection{Large intervals and the extensive limit} \label{sec:large}

At large $\ell$, \eqref{length} gives $\arcsinh(\kappa/\beta_i)=\log(2\kappa/\beta_i)+O(\kappa^{-2})$ and $C_i=\kappa/\beta_i+O(\kappa^{-1})$. Substituting into \eqref{master} yields
\be \label{extensive}
\lim_{\ell\to\infty}\frac{B_{p,\cl}}{c\,\ell}
= \frac{\pi}{24p}\left(\frac{1}{\beta_1}+\frac{1}{\beta_2}-\frac{4}{\beta_1+\beta_2}\right)
= \frac{\pi(\beta_1-\beta_2)^2}{24p\,\beta_1\beta_2(\beta_1+\beta_2)},
\ee
and at the next order
\be \label{largeconst}
\frac{B_{p,\cl}}{c}=\frac{\pi(\beta_1-\beta_2)^2}{24p\,\beta_1\beta_2(\beta_1+\beta_2)}\ell+\frac{p}{3}\,\mathcal C_{+}-\frac{1}{12p}\,\mathcal C_{\mathcal L}+o(1),
\ee
where
\be \label{largecoeffs}
\begin{aligned}
\mathcal C_{+}&=\log 2+\frac{\beta_1^2}{2\beta_1\beta_2}\log\frac{\beta_1}{\beta_1+\beta_2}+\frac{\beta_2^2}{2\beta_1\beta_2}\log\frac{\beta_2}{\beta_1+\beta_2},\\
\mathcal C_{\mathcal L}&=\frac{\beta_1-\beta_2}{\beta_1+\beta_2}\log\frac{\beta_1}{\beta_2}+\log\frac{\beta_1+\beta_2}{2\sqrt{\beta_1\beta_2}}.
\end{aligned}
\ee
The $O(\ell^0)$ term is a finite, scale-invariant offset depending only on the temperatures.

For comparison, global Gibbs states commute, and \eqref{RenyiF} reduces to a partition-function ratio whose classical BTZ action gives
\be \label{Bglobal}
\frac{B_{p,\mathrm{global}}}{c\,V_x}
= \frac{\pi}{24p}\left(\frac{1}{\beta_1}+\frac{1}{\beta_2}-\frac{4}{\beta_1+\beta_2}\right),
\ee
consistent with the holographic global-state fidelity computation of \cite{Xiao:2023hnh}. The extensive coefficient agrees with \eqref{extensive}, while only the interval result \eqref{largeconst} has a finite endpoint contribution. Although the interval RDMs generally do not commute, this calculation does not isolate noncommutativity as the cause of that contribution.

\subsection{A thermal state versus the vacuum} \label{sec:vacuum}

Taking $\beta_1=\beta$ and $\beta_2\to\infty$, one has $\beta_2\arcsinh(\kappa/\beta_2)\to\kappa$ and $C_2\to1$, so \eqref{length} becomes
\be \label{vaclength}
\pi\ell = \kappa + \beta\arcsinh\frac{\kappa}{\beta},
\ee
with $C_1=\sqrt{1+\kappa^2/\beta^2}$. The main formula then reduces to
\be \label{Bvac}
\frac{B_{p,\cl}}{c}
= \frac{p}{6}\left[C_1-1-2\log\frac{C_1+1}{2}\right]
+ \frac{2p-(2p)^{-1}}{6}\log\frac{\kappa(1+C_1)}{\sqrt{\pi\beta\ell\sinh(\pi\ell/\beta)}}.
\ee
At $p=\frac12$ only the first term survives:
\be \label{Bhalfvac}
\frac{B_{1/2,\cl}}{c} = \frac{1}{12}\left[C_1-1-2\log\frac{C_1+1}{2}\right].
\ee
Both expressions vanish as $\ell\to0$, and \eqref{Bhalfvac} matches the vacuum limit of \eqref{Bhalfseries}. Its derivative with respect to $C_1$ is $(C_1-1)/[12(C_1+1)]>0$ for $C_1>1$. Since $C_1$ increases strictly with $\ell$, $B_{1/2,\cl}$ is strictly increasing for $\ell>0$, in agreement with \eqref{rootmonotone}.

The large-interval expansion in this vacuum limit differs from \eqref{largeconst}. Writing $X=\pi\ell/\beta$ and $u=\kappa/\beta$, the length equation gives $u=X-\log(2X)+O(\log X/X)$. Consequently,
\be\label{vaclongAL}
\mathcal A=\frac{X}{2}-\frac32\log X+\frac{\log2-1}{2}+o(1),\qquad
\mathcal L=-\frac{X}{2}+\frac32\log X+\frac{\log2}{2}+o(1).
\ee
For each fixed $p>0$, the asymptotic behavior is
\be\label{vaclong}
\frac{B_{p,\cl}}{c}=\frac{X}{24p}-\frac{\log X}{8p}
+\frac{p}{3}\left(\log2-\frac12\right)-\frac{\log2}{24p}+o(1).
\ee
The extensive slope approaches the $\beta_2\to\infty$ limit of \eqref{extensive}, but the subleading term is logarithmic rather than a finite offset. The finite-temperature large-interval expansion is therefore nonuniform as the second temperature tends to zero; one cannot simply take the vacuum limit in \eqref{largeconst}.

\subsection{Scope of the saddle} \label{sec:scope}

All gravitational results above refer to the selected classical branch. The vacuum-capped boundary compactifies to a sphere rather than a positive-genus surface with conventional competing handlebody channels. We do not construct a noninteger Euclidean Einstein path integral. The genus-zero geometry will also allow an independent, purely CFT derivation in the following section.

\section{Derivation in general two-dimensional CFTs}\label{sec:annulus}

We now derive \eqref{master} directly in a unitary nonchiral two-dimensional CFT with $c_L=c_R=c$, a unique normalizable vacuum and a discrete spectrum on the circle separated from the vacuum by a gap. We take the infinite-line limit first, use a common local UV prescription at the two interval endpoints, and consider the universal cutoff-independent overlap. No large-$c$ approximation will be made.

\subsection{Integer replica indices}

For integer $p>0$, the numerator of \eqref{RenyiF} is the path integral on the alternating-temperature replica surface divided by $(Z_{\beta_1}Z_{\beta_2})^p$. In the channel where the spatial coordinate of each cylinder serves as Euclidean time, evolution towards either spatial infinity projects onto the circle vacuum. The four thermal ends of the two-cylinder quotient, and their lifts on the full replica, thus carry the identity rather than nontrivial operator insertions. After capping these ends the full surface has genus zero, as shown in Section~\ref{sec:mixaction}. This is a property of the CFT sewing geometry, independent of its gravitational interpretation. In the absence of handles and nontrivial primary-field insertions, the universal overlap depends only on the conformal anomaly and is independent of the detailed operator spectrum.

Use the same geometric coordinates $w(z)$ and $f(z)$ of \eqref{wZ} and \eqref{coverf}. Since the uniformized surface is a sphere carrying the vacuum, $\langle T(f)\rangle=0$. The CFT transformation law of the holomorphic stress tensor then gives
\be\label{cftstress}
\langle T(w)\rangle_{\times,p}=
\frac{c}{12}\Sch{f}{w}
=\frac{c}{12}\frac{\Sch{f}{z}-\Sch{w}{z}}{[w'(z)]^2},
\ee
with the analogous antiholomorphic expression. This follows from the exact conformal transformation law, not a semiclassical approximation to the stress tensor. Equivalently one can first keep the stress insertion at nonzero distance from the excised endpoints and then take the cutoff to zero. The ordinary thermal normalization factors are independent of $\ell$. The variation of the CFT path integral under displacement of the slit endpoints is given by stress-tensor contour integrals around the endpoints. The complete contour projects to $p$ turns around $z=1$ in the quotient; time and spatial reflection equate the two chiral contributions and give opposite residues at the two ends. Therefore,
\be\label{cftwardmixed}
-\partial_\ell\log\tr_A[(\rho_{A,\beta_1}\rho_{A,\beta_2})^p]
=-\frac{pc}{6}\Res_{z=1}\frac{\Sch{f}{z}-\Sch{w}{z}}{w'(z)}.
\ee
Here and below length derivatives refer to the universal part in the short-distance cutoff limit.

The key distinction from the bulk calculation is the origin of the stress tensor: in gravity \eqref{stress} follows from the classical Einstein solution and the Brown--Henneaux relation, whereas \eqref{cftstress} follows from the exact CFT transformation law at any $c$. The remaining residue is entirely geometric and is identical to the one evaluated in \eqref{mixedresdetail}--\eqref{mixeddI}. Thus the right-hand side of \eqref{mixeddI} is also the CFT length derivative in \eqref{cftwardmixed}, with no large-$c$ approximation.
For the denominator, the single-cylinder moment is fixed by the two-point function of the cyclic twist fields of holomorphic and antiholomorphic weights $h_n=\bar h_n=c(n-1/n)/24$ on a thermal cylinder \cite{Calabrese:2004eu,Calabrese:2009qy}. With a general common endpoint normalization $k_n$ it reads
\be\label{cftsingle}
\tr_A\rho_{A,\beta_i}^{n}
=k_n\left(\frac{\beta_i}{\pi\epsilon}\sinh\frac{\pi\ell}{\beta_i}\right)^{-\frac{c}{6}(n-1/n)}[1+o(1)].
\ee
For $\epsilon\ll\ell\ll\min(\beta_1,\beta_2)$ the leading local sewing at each endpoint of the mixed replica is the same $2p$-cycle as in the equal-temperature replica. Hence its integration constant has the same local factor $k_{2p}$, independent of $\beta_i$ in this limit. Integrating \eqref{cftwardmixed} using \eqref{mixeddI} and \eqref{ABderiv} yields
\be\label{cftmixed}
\tr_A[(\rho_{A,\beta_1}\rho_{A,\beta_2})^p]
=k_{2p}\exp\!\left\{-\frac{c}{6}\left[2p\,\mathcal A+
\left(2p-\frac{1}{2p}\right)\mathcal B\right]\right\}[1+o(1)].
\ee
Using \eqref{cftsingle} at $n=2p$, the factor $k_{2p}$ and the cutoff terms cancel in \eqref{RenyiF}. The universal CFT distance is consequently
\be\label{cftmain}
B_p=\frac{c p}{3}(\mathcal A+\mathcal L)-\frac{c}{12p}\mathcal L,\qquad p\in\mathbb Z_{>0}.
\ee
All functions in \eqref{cftmain} are defined by the geometry in \eqref{length}, \eqref{ABdef} and \eqref{calLdef}. This reproduces \eqref{master} exactly, with no expansion in $1/c$, the interval length or the difference between the temperatures. The argument uses vacuum projection, the genus-zero replica and the local endpoint normalization. It applies equally at small central charge in CFTs satisfying these conditions, and does not imply a corresponding universality at finite spatial volume, for several disjoint intervals, or in theories without the stated vacuum properties.

\subsection{Continuation to real replica indices}

The common conformal boundary cutoff \cite{Ohmori:2014eia,Cardy:2016fqc} gives an annulus for the mixed replica, with width $W_\times=\mathcal B+o(1)$ and angular period $2\pi p$. The vacuum-channel contribution $\log Z=c W_\times/(12p)+\log(g_-g_+)+o(1)$ and the Weyl factor linear in $p$ motivate the index dependence in \eqref{cftmain}. The common boundary entropies cancel in the normalized overlap. We adopt the natural continuation of \eqref{cftmain} to $p>0$, with $B_{1/2}=c\mathcal A/6$. Proving its uniqueness for physical real-index traces is beyond our scope.

\section{Conclusion} \label{sec:concl}

We derived the logarithmic overlap \eqref{master} from the classical gravitational replica action and independently from the exact CFT stress-tensor transformation law on a vacuum-capped genus-zero surface. The result at integer replica indices applies to general unitary nonchiral two-dimensional CFTs with a unique normalizable vacuum separated from the rest of the discrete spectrum on the circle. In the infinite-line single-interval setting, it is exact at arbitrary central charge and depends on the CFT only through $c$, under the conditions of Section~\ref{sec:annulus}. The natural continuation depends on two geometric functions, is positive and strictly increases with interval length for unequal temperatures, and has a unique minimum as a function of the replica index. It reproduces the short-interval OPE through order $\ell^8$, the extensive global Gibbs slope, and a finite endpoint contribution. We also obtained the nearly equal-temperature and vacuum limits; in the latter case a logarithmic correction $-c\log(\pi\ell/\beta)/(8p)$ reveals the nonuniformity of the finite-temperature large-interval expansion.

The conformally regulated annulus naturally motivates the continuation to real positive indices, including the candidate expression for the Uhlmann root fidelity at $p=\frac12$. A regulator-independent proof that the continued quantity equals the physical real-index trace is left open. Extending the calculation to more intervals, finite spatial circles, or heavy primary states introduces nontrivial moduli, non-vacuum channels, and possible saddle competition \cite{Lewkowycz:2013nqa,Dong:2016fnf,Faulkner:2013ana,Zhang:2025vaq,Kudler-Flam:2021alo,Zhang:2016rja,Sui:2025qve,Wang:2026sad}.

\section*{Acknowledgements}

This work is supported by the National Natural Science Foundation of China (Grant No. 12205217) and the Tianjin University Self-Innovation Fund Extreme Basic Research Project (Grant No. 2025XJ21-0007). AI-assisted tools, including ChatGPT and DeepSeek, were used for technical review, symbolic and numerical checks, and manuscript editing. The authors have carefully reviewed and checked all content and take full responsibility.

\providecommand{\href}[2]{#2}\begingroup\raggedright\endgroup


\end{document}